\documentclass[12pt]{article}
\usepackage[a4paper,margin=1.02in]{geometry}
\usepackage[T1]{fontenc}
\usepackage[utf8]{inputenc}
\usepackage{lmodern}
\usepackage{graphicx}
\usepackage{amsmath,amssymb,bm}
\usepackage{booktabs}
\usepackage{microtype}
\usepackage{setspace}
\usepackage{caption}
\usepackage[super,sort&compress]{natbib}
\setcitestyle{citesep={,}}
\usepackage{placeins}
\usepackage{xcolor}
\colorlet{docnotelinkcolor}{blue!65!black}
\usepackage[colorlinks=true,citecolor=blue!65!black,linkcolor=blue!55!black,urlcolor=blue!55!black]{hyperref}
\usepackage{enumitem}

\usepackage[mathlines]{lineno}
\newcommand{\kms}{\mathrm{km\,s^{-1}}}
\newcommand{\kpc}{\mathrm{kpc}}
\newcommand{\Msun}{M_{\odot}}
\newcommand{\RGC}{R_{\rm GC}}

\newcommand{\email}[1]{\href{mailto:#1}{#1}}

\begin{document}

\noindent
{\raggedright\fontsize{17}{21}\selectfont\sffamily\bfseries
A vast outer-disc stellar structure biases the inferred mass of the Milky Way
\par}

\vspace{1.0em}

\begingroup
\raggedright
\setstretch{1.15}
\setlength{\parindent}{0pt}

{\large
Zheng-Long Wang$^{1,2,*}$, Yang Huang$^{3,4,*}$,
Jie Wang$^{4,3}$, Wenda Li$^{4,3}$
\& Yi-Zhong Fan$^{1,2,*}$
\par}

\vspace{0.8em}

{\small
$^{1}$Key Laboratory of Dark Matter and Space Astronomy,
Purple Mountain Observatory, Chinese Academy of Sciences,
Nanjing 210033, People's Republic of China\\
$^{2}$School of Astronomy and Space Science,
University of Science and Technology of China,
Hefei, Anhui 230026, People's Republic of China\\
$^{3}$School of Astronomy and Space Science,
University of Chinese Academy of Sciences,
Beijing 100049, People's Republic of China\\
$^{4}$National Astronomical Observatories,
Chinese Academy of Sciences,
Beijing 100101, People's Republic of China\\[0.5em]
$^{*}$e-mail: \email{zlwang@pmo.ac.cn}; 
\email{huangyang@ucas.ac.cn}; 
\email{yzfan@pmo.ac.cn}
\par}

\endgroup

\vspace{0.8em}

\textbf{The Milky Way's mass remains disputed, as recent measurements of steeply declining outer-disc rotation curves imply masses several times smaller than those inferred from distant halo tracers \citep{Bland_Hawthorn_2016,Ou2024,Jiao2023,2026NewAR.10301758M}. Here, using data from APOGEE, LAMOST and Gaia, we identify a kinematic ridge spanning Galactocentric radii of $14.5-25$~kpc, exhibiting coherent inward radial motion and locally contributing more than half of the stellar sample. Spatial, kinematic and chemical evidence links this ridge to the Monoceros Ring and Triangulum--Andromeda overdensity \citep{Bergemann2018,Newberg2002,RochaPinto2004}, showing they are manifestations of a perturbed outer-disc structure extending over 20~kpc in each of the three spatial dimensions. Beyond 18~kpc, the ridge rotates systematically more slowly than the underlying disc population. Correcting for this component transforms the inferred outer rotation curve from steeply declining to nearly flat, raising the inferred circular speed by up to 20~km\,s$^{-1}$. This substantially weakens the evidence for an exceptionally low-mass dark matter halo, allowing more massive halo models to reconcile disc dynamics with independent outer-halo mass constraints. Our findings unify seemingly distinct Galactic anticentre overdensities within a common dynamical picture and reveal how stellar structures shaped by a galaxy's dynamical history can systematically bias its mass measurements.
}

The mass of the Milky Way is fundamental to understanding its formation history and the distribution of its dark matter~\citep{Bland_Hawthorn_2016}. Dynamical measurements using distant halo stars, globular clusters, stellar streams and satellites generally favour a mass of approximately $10^{12}\,M_\odot$ \citep{
1996ApJ...457..228K,
2008ApJ...684.1143X,Watkins2019,
Deason2021,
Vasiliev2021,
Zhang2025}. Yet recent measurements of the Galactic rotation curve based on Gaia stellar kinematics suggest a steep decline in the outer disc, implying masses as low as $2\times10^{11}\,M_\odot$ \citep{Jiao2023,Ou2024,Jiao2026}. If confirmed, such a low mass would make the Milky Way exceptional among spiral galaxies of comparable stellar mass, with important implications for its dark matter content and galaxy formation efficiency, while a genuinely Keplerian decline would challenge expectations from both the standard $\Lambda$CDM cosmological framework and modified Newtonian dynamics \citep{2026NewAR.10301758M}. This discrepancy may arise, at least in part, from departures from dynamical equilibrium in stellar populations used to trace the Galactic gravitational potential. Inferring the circular speed from stellar motions generally relies on the assumption of dynamical equilibrium, whereas coherent streaming and phase-space substructures can alter the velocity moments entering the Jeans equations \citep{MartinezMedina2019,Koop2024,Ou2025}. Such non-equilibrium features, including kinematic ridges,
phase spirals and rings, are widespread throughout the
Galactic disc \citep{
Antoja2018,
Ramos2018,
GaiaCollaboration2021,
McMillan2022%
}. Their spatial distributions, stellar populations and chemical abundances favour a perturbed disc origin \citep{Xu2015,PriceWhelan2015,Sheffield2018,Bergemann2018,Abuchaim2023}. Together, these observations reveal a dynamically complex outer disc, raising the possibility that its stellar motions may provide a systematically biased measure of the underlying gravitational potential.

In this work, we link this mass discrepancy to another long-standing puzzle: the nature of the stellar overdensities in the Galactic anticentre. Using stellar data from APOGEE, LAMOST and Gaia, we identify a kinematic ridge exhibiting coherent inward radial motion within a broader outer-disc population. Its spatial distribution, kinematics and chemical properties link the Monoceros Ring and the Triangulum--Andromeda overdensity to the stellar disc near the Galactic plane. The presence of this structure also has important consequences for dynamical measurements of the Galactic gravitational field. By accounting for the ridge, we show that more massive Galactic halo models can reproduce the disc kinematics while remaining consistent with independent outer-halo mass measurements. Our findings suggest that the previously reported near-Keplerian decline of the Galactic rotation curve largely arises from this stellar structure rather than reflecting the underlying gravitational potential.

\subsection*{An inward-moving ridge in the outer disc}

\begin{figure}[p]
\centering
\includegraphics[width=\textwidth,height=0.70\textheight,keepaspectratio]{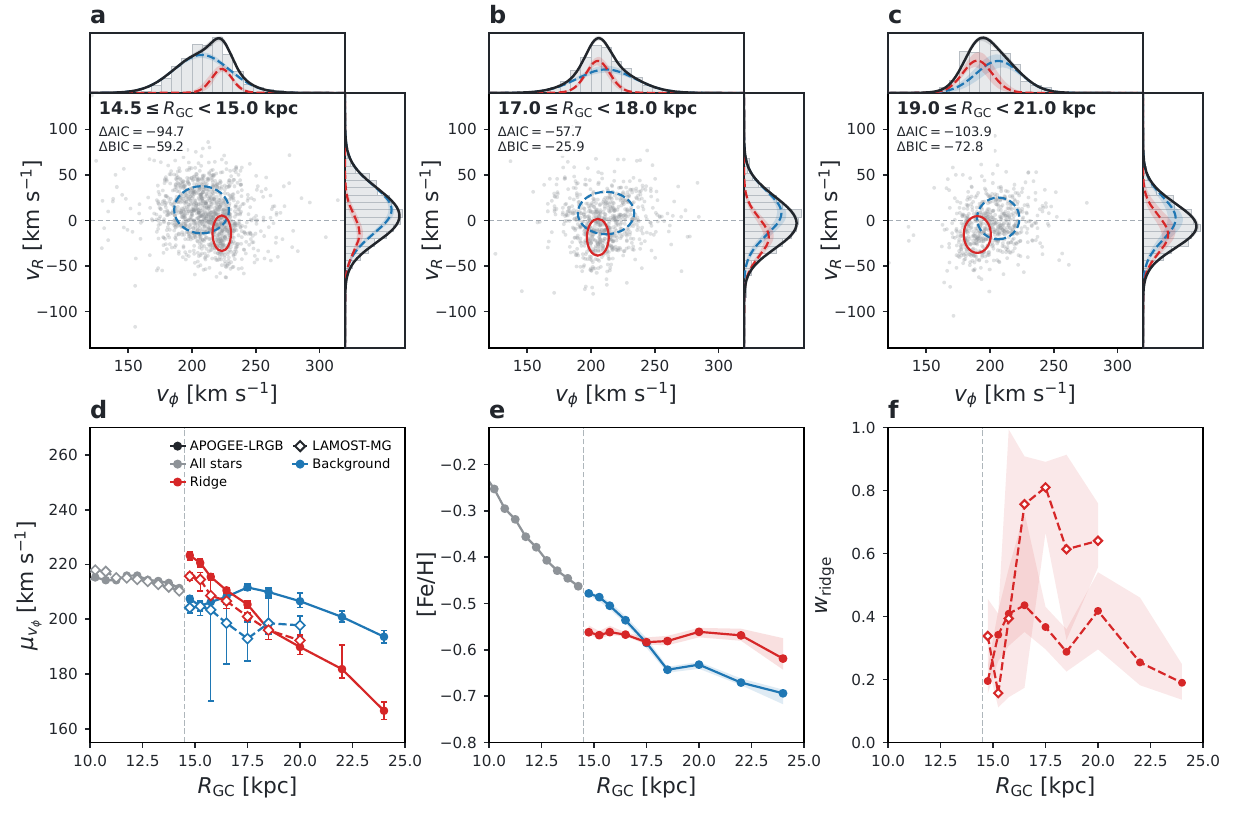}

\caption{\textbf{An inward-moving velocity ridge in the outer Milky Way.}
All panels use the wider-footprint stellar samples.
\textbf{a--c,} Azimuthal--radial velocity distributions of APOGEE--Gaia LRGB stars in three representative Galactocentric radial bins. Grey points show individual stars. Red and blue ellipses represent the projected intrinsic Gaussian distributions of the ridge and broad background components, respectively, obtained from the nominal fits. The corresponding one-dimensional marginal distributions, convolved with individual stellar measurement uncertainties, are shown in red and blue, with their sum in black. Annotations give $\Delta$AIC and $\Delta$BIC, defined as the two-component minus one-component values of the Akaike and Bayesian information criteria, respectively; negative values favour the two-component model.
\textbf{d,} Mean azimuthal velocities, $\mu_{V_\phi}$, of all stars (grey), the ridge (red) and the background (blue).
\textbf{e,} Median metallicities, [Fe/H], of all stars (grey), high-probability ridge members ($P_{\rm ridge}>0.6$; red) and high-probability background members ($P_{\rm ridge}<0.4$; blue) in the LRGB sample.
\textbf{f,} Radial profiles of the fitted ridge mixture weight, $w_{\rm ridge}$, for the LRGB and M-giant samples.
Filled circles and open diamonds in \textbf{d,f} denote the APOGEE--Gaia LRGB and LAMOST M-giant samples, respectively.
The two-component decomposition is adopted only at $R_{\rm GC}\geq14.5$\,kpc; at smaller radii, only all-star results are shown in \textbf{d,e}. Error bars and shaded bands indicate the 16th--84th percentiles of the bootstrap distributions.}
\label{fig:mixture}
\end{figure}

We identify a kinematic ridge exhibiting coherent inward radial motion in the distribution of stellar azimuthal and radial velocities ($V_\phi$--$V_R$) in the outer Milky Way. A distinct concentration of inward-moving stars is clearly visible in the APOGEE--Gaia luminous red-giant branch (LRGB) sample (Fig.~\ref{fig:mixture}a--c), with a similar feature present in the LAMOST DR9 M-giant sample (Extended Data Fig.~\ref{fig:ed2}a--c). The LRGB stars are drawn from the spectrophotometric-distance catalogue previously used to derive the steeply declining outer rotation curve \citep{Ou2024}, whereas the distances of the M giants \citep{LiMgiant2023} are estimated from a metallicity-dependent near-infrared colour--absolute-magnitude relation \citep{Qiu2023}. The detection of this feature in two independently selected stellar samples with different distance estimators supports its robustness. We analyze the stellar velocity distributions across a broad range of Galactocentric radii, extending to 25~kpc in the LRGB sample, without imposing additional restrictions on Galactocentric azimuth or height above or below the Galactic plane. At $\RGC<14.5\,\kpc$, the velocity distribution is approximately unimodal and Gaussian. At larger radii, however, a distinct concentration of inward-moving stars with a relatively narrow distribution in $V_\phi$ emerges against the broader stellar background. To characterize this structure quantitatively, we separate it from the background using a three-dimensional Gaussian-mixture model in $(V_\phi,V_R,V_Z)$ that accounts for the measurement covariance of each star. Both the Akaike information criterion (AIC) and the Bayesian information criterion (BIC) favour the two-component model in most of the radial bins examined (Extended Data Figs.~\ref{fig:ed1} and \ref{fig:ed2}a--c). The ridge can be traced from approximately 14.5~kpc to the outermost radial bin at 23--25~kpc. The inner limit marks the onset of reliable kinematic separation from the underlying disc population and does not necessarily correspond to the physical inner boundary of the structure.

Despite its large radial extent, the ridge exhibits remarkably coherent kinematics. Its mean radial motion is consistently directed towards the Galactic centre, with typical inward speeds of $10$--$20\,\kms$ (Extended Data Fig.~\ref{fig:ed2}e), while its mean azimuthal velocity declines from approximately $220\,\kms$ at 15~kpc to $170\,\kms$ at 23--25~kpc (Fig.~\ref{fig:mixture}d). Beyond approximately 18~kpc, the ridge rotates systematically more slowly than the underlying disc population, with the rotational lag increasing towards larger radii. Its intrinsic azimuthal velocity dispersion is also substantially lower than that of the background population, distinguishing it as a kinematically colder population in the azimuthal direction (Extended Data Fig.~\ref{fig:ed2}g). Both stellar samples exhibit similar kinematic trends (Extended Data Fig.~\ref{fig:ed2}d--i).

Chemically, the APOGEE stars associated with the ridge predominantly occupy the low-$\alpha$ sequence characteristic of the thin disc. Their radial metallicity trend, however, differs markedly from that of the background population: the median iron abundance of the ridge remains nearly constant at $[\mathrm{Fe/H}]\simeq-0.6$ across its large radial extent, whereas that of the background decreases progressively towards larger radii (Fig.~\ref{fig:mixture}e). While the background population broadly continues the kinematic and chemical trends of the inner disc, the ridge emerges as a distinct stellar component with its own radial trends. Notably, the ridge accounts for a substantial fraction of the observed outer-disc stellar population, with its fitted mixture weight locally exceeding 50\% in the M-giant sample (Fig.~\ref{fig:mixture}f). Its large fractional contribution, together with its increasing rotational lag, can substantially bias the stellar velocity moments used to infer the Galactic gravitational field.

\subsection*{A vast perturbed outer-disc structure}

\begin{figure}[p]
\centering
\includegraphics[width=\textwidth,height=0.70\textheight,keepaspectratio]{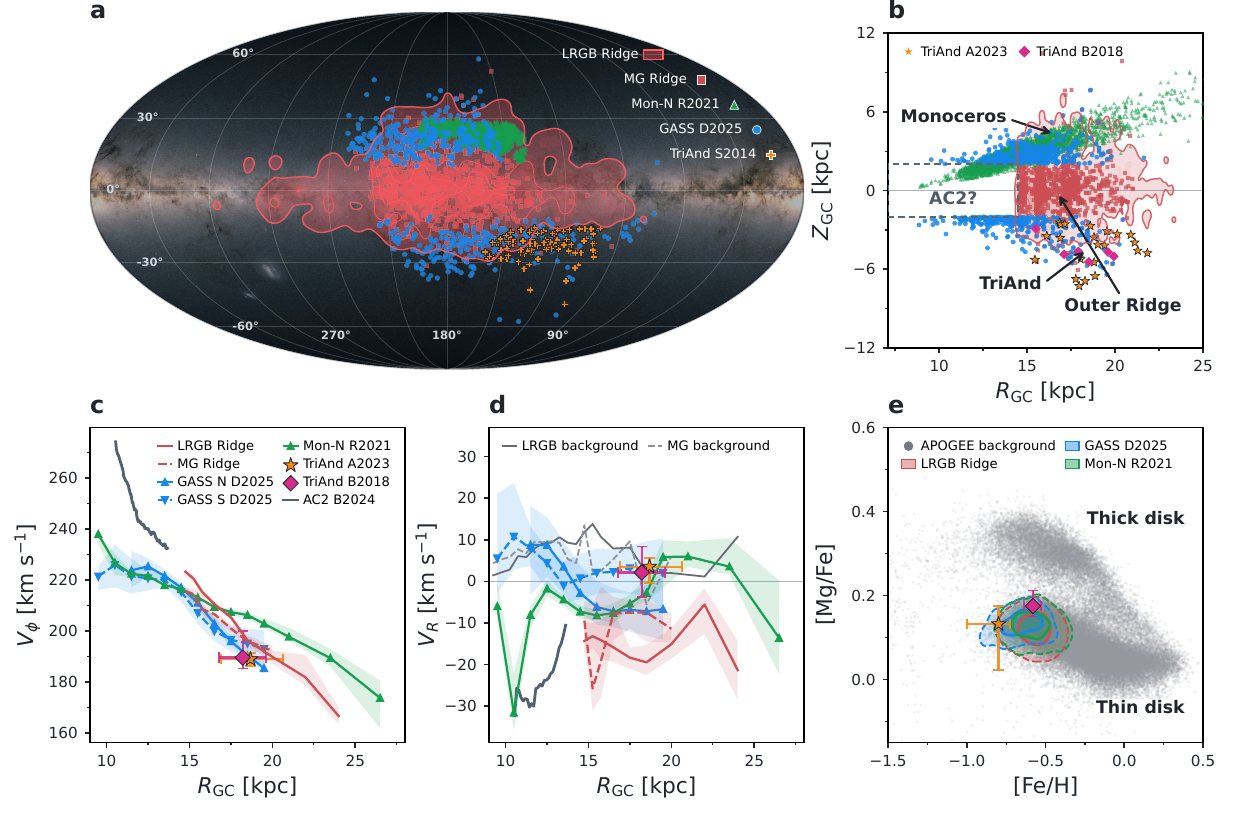}

\caption{\textbf{Continuity between the outer-disc ridge and Galactic anticentre overdensities.}
\textbf{a,} Galactic longitude and latitude in a Mollweide projection centred on the Galactic anticentre, showing the APOGEE--Gaia LRGB and LAMOST M-giant (MG) ridge members, northern Monoceros from Ramos et al.\citep{Ramos2021} (Mon-N R2021), Galactic Anticentre Substructure Stars from Ding et al.\citep{Ding2025} (GASS D2025), and Triangulum--Andromeda from Sheffield et al.\citep{Sheffield2014} (TriAnd S2014), overlaid on a Gaia all-sky image.
\textbf{b,} Distribution in Galactocentric radius $R_{\rm GC}$ and height $Z_{\rm GC}$ of the two ridge samples, northern Monoceros, GASS and the TriAnd samples from Abuchaim et al.\citep{Abuchaim2023} (TriAnd A2023) and Bergemann et al.\citep{Bergemann2018} (TriAnd B2018). Red contours and shading in \textbf{a,b} show the smoothed spatial density of LRGB ridge members.
\textbf{c--d,} Azimuthal and radial velocities as a function of Galactocentric radius, respectively. Solid and dashed red curves show the fitted ridge means for the LRGB and MG samples, respectively. Grey curves in \textbf{d} show the background means, joined to the single-component results at $R_{\rm GC}<14.5$\,kpc. Monoceros and GASS are represented by radial-bin median velocity estimates, with GASS divided into northern (GASS N) and southern (GASS S) populations by Galactic latitude. Shaded bands indicate the 16th--84th bootstrap percentiles, including measurement uncertainty propagation for GASS. TriAnd symbols show sample medians, with horizontal error bars indicating the 16th--84th percentiles of the stellar radius distribution and vertical error bars indicating the corresponding bootstrap intervals of the median velocities, incorporating individual velocity uncertainties where available. The AC2 reference track is from Bernet et al.\citep{Bernet2024} (AC2 B2024).
\textbf{e,} Chemical abundance distributions in the [Mg/Fe]--[Fe/H] plane, with APOGEE background stars shown in grey. Solid and dashed contours represent the two-dimensional $1\sigma$ and $2\sigma$ density regions, respectively, for the LRGB ridge, GASS and northern Monoceros. TriAnd symbols show sample medians, with error bars spanning the 16th--84th percentiles of the stellar abundance distributions.
Ridge members in \textbf{a,b,e} are selected with $P_{\rm ridge}>0.6$.}
\label{fig:overdensities}
\end{figure}

When mapped in three-dimensional space, the ridge connects regions of the outer Milky Way that had been treated as separate stellar overdensities. Stars with ridge membership probabilities greater than 0.6 extend from the vicinity of the Galactic plane northwards into the Monoceros Ring and southwards into the Triangulum--Andromeda (TriAnd) region (Fig.~\ref{fig:overdensities}a,b). These two prominent overdensities were originally discovered at different distances and heights from the Galactic plane \citep{Newberg2002,RochaPinto2004,Sheffield2014,Ramos2021}. Although previous studies of their stellar populations, kinematics and chemical abundances have supported a Galactic disc origin \citep{Li2017,Sheffield2018,Bergemann2018,Abuchaim2023,Borbolato2024}, whether these overdensities connect continuously to the disc near the Galactic plane has remained an open question. The ridge members also overlap spatially with the Galactic Anticenter Substructure Stars (GASS), a broader stellar population identified in integrals-of-motion space \citep{Li2021,Ding2025}. GASS encompasses candidate members of several anticentre overdensities, including the Monoceros Ring and TriAnd, and extends towards the Galactic plane. Across a vast region of the outer disc---the combined stellar populations span more than 20~kpc along each of the three Galactocentric Cartesian axes---the ridge thus links these previously identified overdensities (Extended Data Fig.~\ref{fig:ed3}a--c).

Despite this enormous spatial extent, these stellar populations share broadly consistent kinematic properties. Their mean azimuthal velocities follow the radial decline traced by the ridge, and their azimuthal velocity dispersions are generally lower than those of the broad disc background (Fig.~\ref{fig:overdensities}c and Extended Data Fig.~\ref{fig:ed3}d). Monoceros and parts of the broader GASS population also share the inward radial motion of the ridge at 15--20~kpc, although the sparsely sampled TriAnd population exhibits no clear net radial motion, consistent with its lower signal-to-noise rather than a genuine kinematic offset (Fig.~\ref{fig:overdensities}d). Their chemical abundances reinforce this connection: the ridge, Monoceros and GASS cluster in a relatively narrow locus near the metal-poor end of the low-$\alpha$ sequence of the thin disc, centred at $[\mathrm{Fe/H}]\simeq-0.6$ with intermediate $[\mathrm{Mg/Fe}]$, while TriAnd stars occupy a similar abundance range (Fig.~\ref{fig:overdensities}e).Together, these spatial, kinematic and chemical connections suggest that the seemingly distinct anticentre overdensities are different manifestations of a vast, continuous and dynamically perturbed outer disc. The ridge, identified independently of these overdensities, therefore provides a kinematic bridge between these distant overdensities and the stellar disc near the Galactic plane.


At smaller Galactocentric radii, Gaia observations have revealed two kinematic ridges in the Galactic disc towards the anticentre, AC1 and AC2. At comparable radii, AC1 exhibits outward radial motion and rotates more slowly than AC2, which exhibits inward radial motion \citep{GaiaCollaboration2021,Bernet2024}. Previous work has suggested that AC2 may extend smoothly to larger Galactocentric radii in $V_\phi$ \citep{Laporte2022}. The ridge identified here exhibits a smooth continuation of AC2 in both $V_\phi$ and $V_R$ (Fig.~\ref{fig:overdensities}c,d). The azimuthal velocities of Monoceros and GASS deviate from this continuous trend at smaller radii, possibly reflecting the presence of multiple kinematic populations in these samples. Indeed, A13 and the Anticentre Stream (ACS) share broadly similar chemical abundance patterns with the ridge and the other anticentre overdensities \citep{Bergemann2018,Abuchaim2023,Li2021,Ding2025,Sheffield2018,Laporte2020,Qiao2024}. However, A13 stars from Li et al.~\citep{Li2017} exhibit outward radial motion, as reported for ACS \citep{Lambert2026}, in contrast to the inward motions of the ridge and Monoceros. These outward motions suggest that A13 and ACS may connect to AC1 at smaller radii. Taken together, the chemical similarities and contrasting kinematics of these structures suggest that they may trace two distinct branches of the Galactic disc's dynamical response to a common perturbation.

\subsection*{Consequences for the Milky Way's inferred mass}

The vast perturbed structure identified above extends into the near-plane anticentre region commonly used to measure the Galactic rotation curve \citep{Eilers2019,Ou2024}. Advances in stellar distance estimation have enabled measurements of the circular speed beyond $20\,\kpc$, through statistical deconvolution of Gaia parallax errors \citep{Wang2023,Jiao2023%
} and spectrophotometric distances for luminous red giants \citep{Eilers2019,Zhou2023,Ou2024}. However, these analyses generally use the velocity moments of the selected stellar population as a whole, without explicitly separating coherent kinematic substructures. To assess the impact of the ridge, we restrict the APOGEE--Gaia LRGB sample to within $30^\circ$ in Galactocentric azimuth of the anticentre, adopt a radius-dependent vertical cut ($|Z_{\rm GC}|<1\,\kpc$ or $|Z_{\rm GC}|/\RGC<\tan6^\circ$), and select the low-$\alpha$ disc sequence in the $[\mathrm{Mg/Fe}]$--$[\mathrm{Fe/H}]$ plane to reduce thick-disc contamination (Extended Data Fig.~\ref{fig:ed4}a--c). From this same sample, we derive two rotation curves within an identical axisymmetric Jeans framework, using velocity moments from single-component error-aware Gaussian fits to all stars or those of the broad background component (BG) after separating the ridge at $\RGC\geq14.5\,\kpc$. At smaller radii, both calculations use the same all-star velocity moments. We adopt a common exponential tracer-density profile, additionally weighted by the radial background fraction for the BG calculation (Methods), while keeping the Galactic parameters and uncertainty propagation unchanged.

The mean velocities and intrinsic velocity dispersions of the BG component connect smoothly to those of the bulk stellar disc at smaller radii, whereas the ridge exhibits marked offsets, particularly in mean radial velocity and azimuthal velocity dispersion (Extended Data Fig.~\ref{fig:ed2}). The BG component therefore appears to represent a natural continuation of the main stellar disc, whereas the ridge traces the near-plane portion of the vast perturbed structure.

\begin{figure}[p]
\centering
\includegraphics[width=\textwidth,height=0.70\textheight,keepaspectratio]{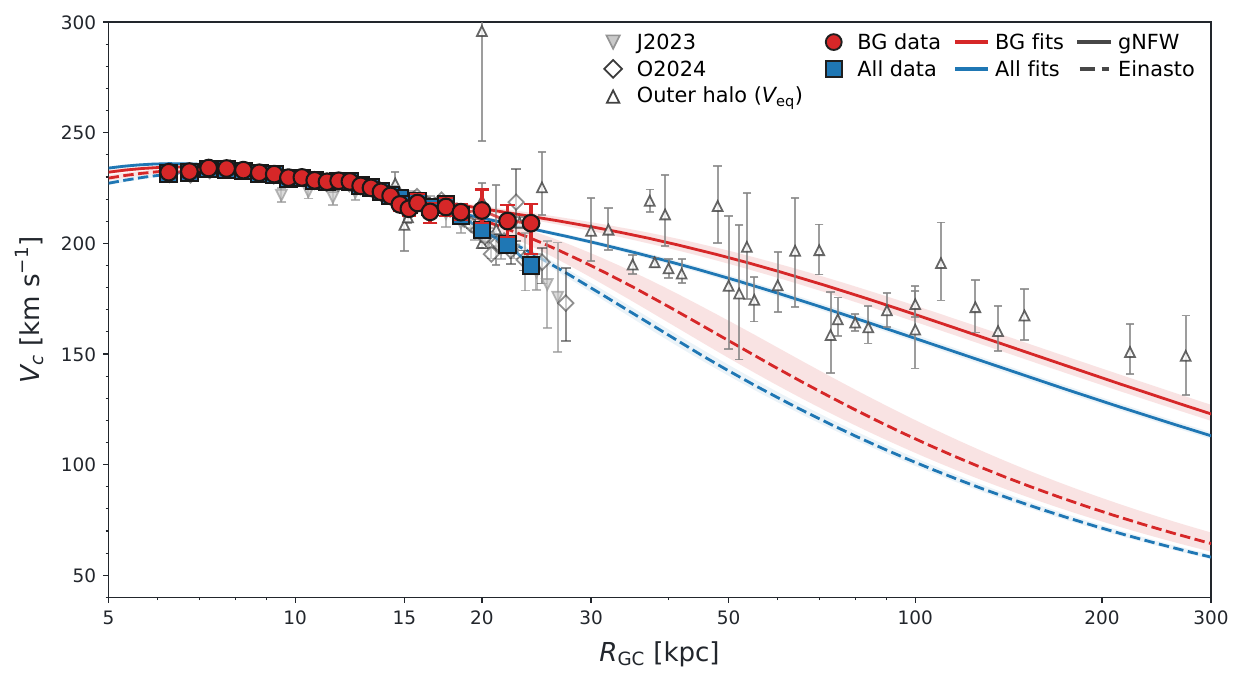}

\caption{\textbf{Separating the ridge raises the inferred outer circular speed.}
Circular speeds inferred using the same Jeans framework for the all-star (blue squares) and broad-background (BG; red circles) populations of the near-plane APOGEE--Gaia LRGB sample. Error bars indicate the 16th--84th percentiles of the propagated circular-speed distributions.
Models comprise fixed baryonic components and either a gNFW (solid) or Einasto (dashed) dark matter halo, fitted to the respective disc rotation curves and extrapolated to 300 kpc. Shaded bands span the central 68\% of the posterior model predictions.
Published rotation curves are from Jiao et al.\citep{Jiao2023} (J2023) and Ou et al.\citep{Ou2024} (O2024).
Open triangles show independent outer-halo enclosed-mass measurements compiled by Hunt and Vasiliev\citep{HuntVasiliev2025}, expressed as spherical-equivalent speeds $V_{\rm eq}(r)=\sqrt{GM(<r)/r}$ at spherical radius $r$. These measurements are not included in the halo fits.}
\label{fig:mass}
\end{figure}

Beyond approximately 18~kpc, the ridge contributes substantially to the observed stellar population and rotates systematically more slowly than the BG component. The all-star rotation curve declines steeply, resembling previous measurements \citep{Jiao2023,Ou2024}, whereas the BG rotation curve remains nearly flat, with circular speeds up to $20\,\kms$ higher (Fig.~\ref{fig:mass}). This difference is dominated by the azimuthal velocity second moment, $\overline{V_\phi^2}$, reflecting the slower rotation and lower azimuthal velocity dispersion of the ridge, while the other Jeans terms make comparatively small contributions (Extended Data Fig.~\ref{fig:ed4}d--f). The ridge thus accounts for a substantial part of the apparent steep decline in the Jeans-inferred outer rotation curve.

We fit both rotation curves using the same baryonic mass model and either an Einasto or a generalised Navarro--Frenk--White (gNFW) dark matter halo. The declining all-star rotation curve strongly favours a low-mass Einasto model ($M_{200}\simeq2.36\times10^{11}\,\Msun$) over a more massive gNFW model ($\Delta\chi^2_{\rm RC}=66.4$). Once the ridge is separated, this preference is substantially weakened ($\Delta\chi^2_{\rm RC}=5.9$), and a much more massive gNFW model ($M_{200}\simeq9.10\times10^{11}\,\Msun$) provides a good fit to the BG rotation curve, with a reduced chi-square of 0.71 (Table~\ref{tab:halo_fits}). Here, $M_{200}$ denotes the total Galactic mass, including dark matter and baryons, within the radius where the mean enclosed density is 200 times the critical density of the Universe.

Independent enclosed-mass measurements from distant halo tracers \citep{HuntVasiliev2025} provide a further test. Both low-mass Einasto models substantially underpredict these masses, whereas the gNFW model fitted to the all-star rotation curve agrees more closely with the outer-halo measurements but poorly reproduces the disc rotation curve. In contrast, the gNFW model fitted to the BG rotation curve provides a smooth connection to the spherical-equivalent speeds inferred from distant halo tracers (Fig.~\ref{fig:mass}), reducing the outer-halo discrepancy statistic from $\chi^2_{\rm outer}=408.8$ for the BG Einasto model to 59.7 (Table~\ref{tab:halo_fits}). As these external measurements are not included in the disc fits, they provide an independent consistency check. Together, the kinematic continuity of the BG component with the inner stellar disc and the agreement of its inferred mass profile with independent outer-halo measurements suggest that the BG population more faithfully traces the underlying Galactic gravitational potential and that its inferred rotation curve is likely closer to the true circular-speed curve. Separating the observed ridge thus substantially alleviates the apparent Milky Way mass discrepancy without invoking simulation-based non-equilibrium corrections \citep{Ou2025}.

\subsection*{A Galactic-scale disc disturbance}

The physical origin of this extended disturbance remains to be established. Encounters with satellite galaxies such as Sagittarius offer a plausible explanation for its large spatial extent and coherent stellar motions. Satellite passages can excite both vertical waves and radial motions through direct tidal forcing and the gravitational response of the dark halo \citep{Purcell2011,Laporte2018%
}. Simulations have indeed reproduced Monoceros- and TriAnd-like overdensities as different regions of a single perturbed disc \citep{Laporte2018}. Both external tidal perturbations and internal dynamical processes can generate kinematic ridges and coherent stellar motions \citep{Antoja2022,Hunt2018,Fragkoudi2019%
}, although their ability to account for the observed structure on such large spatial scales remains unclear. 
Complementary evidence from stellar ages and chemical abundances suggests that radial migration has extended the Galactic disc well beyond its star-forming region \citep{Lian2026}. Notably, stars between 16 and 20~kpc in that study exhibit nearly invariant chemical abundance distributions, with characteristic values of $[\mathrm{Fe/H}]\simeq-0.6$ and $[\mathrm{Mg/Fe}]\simeq0.12$, similar to those of the ridge identified here. Whether these chemical similarities reflect a common dynamical history remains to be explored.
Our results pose a new challenge for dynamical models: reproducing not only the distant stellar overdensities but also their connection to the near-plane velocity distribution and the radial evolution of the ridge. Whether the different kinematic branches of the anticentre can be explained by a common perturbation or require multiple dynamical processes remains an open question.

More homogeneous and precise stellar distances, more complete radial-velocity coverage and well-characterised selection functions will be essential for mapping the three-dimensional structure and different kinematic branches of the perturbed disc. Stellar ages offer an additional temporal constraint: a deficit of stars younger than a characteristic age in the ridge, relative to the surrounding disc, could help constrain the epoch of excitation, once selection effects, star formation histories and the age dependence of the dynamical response are accounted for. Combined with dynamical modelling, these measurements could allow us to reconstruct the timing and evolution of the disturbance from the present-day stellar populations.

Beyond its origin, this structure provides a direct observational link between Galactic disc perturbations and uncertainties in dynamical mass estimates. Previous studies have shown that kinematic ridges and departures from equilibrium can affect rotation-curve measurements \citep{MartinezMedina2019,Koop2024,Ou2025}. Here, we identify a specific Galactic-scale structure directly from observations and quantify its influence on the inferred rotation curve and dark matter halo. Although separating the ridge does not guarantee dynamical equilibrium in the remaining stellar population, the resulting improvement in agreement with independent outer-halo mass measurements suggests that identifying and accounting for coherent stellar structures can substantially improve dynamical mass inference. The present-day gravitational field of the Milky Way may therefore be more reliably inferred when the dynamical consequences of its past perturbations are explicitly considered.

The implications extend beyond the Milky Way. Integral-field spectroscopy provides spatially resolved stellar kinematics for thousands of external galaxies, enabling dynamical measurements of their mass distributions \citep{Bundy2015,
Zhu2025}. Yet integrated-light spectra combine the luminosity-weighted motions of unresolved stellar populations, potentially concealing large-scale coherent flows even in apparently smooth velocity fields. Such motions, if not captured by the adopted dynamical models, may introduce systematic biases in the inferred mass distributions. The Milky Way, where individual stars can be resolved, provides a unique laboratory for identifying these effects and understanding their physical origin. More broadly, our findings highlight a fundamental challenge in weighing galaxies: disentangling the imprint of their present-day gravitational fields from that of their dynamical histories in the observed stellar motions.

\clearpage

\begin{table*}[t]
\centering
\caption{
Galactic mass estimates and chi-square statistics from the all-star and BG rotation curves.
$M_{200}$ denotes the total mass, including dark matter and baryons, enclosed within the radius where the mean enclosed density equals $200\rho_{\rm crit}$.
Quoted masses are posterior medians, with uncertainties spanning the 16th--84th percentiles.
Each rotation curve comprises 26 data points, with 23 degrees of freedom in the halo-model fits.
The 30 outer-halo mass measurements are used only for external consistency assessment.
The reported $\chi^2_{\rm RC+outer}$ is the sum of the minimum sampled rotation-curve chi-square and a descriptive outer-halo discrepancy statistic, not the result of a joint fit.
}
\label{tab:halo_fits}
\small
\renewcommand{\arraystretch}{1.4}
\setlength{\tabcolsep}{9pt}
\begin{tabular}{llcccc}
\hline\hline
Rotation curve
& Halo model
& $M_{200}$
& $\chi^2_{\rm RC,min}$
& $\chi^2_{\rm outer}$
& $\chi^2_{\rm RC+outer}$ \\
&
&
$(10^{11}\,M_\odot)$
&
&
& \\
\hline
All-stars
& Einasto
& $2.36^{+0.09}_{-0.08}$
& 15.9
& 1595.6
& 1611.5 \\
All-stars
& gNFW
& $7.59^{+0.23}_{-0.21}$
& 82.3
& 86.6
& 168.9 \\
BG
& Einasto
& $2.87^{+0.47}_{-0.30}$
& 10.5
& 408.8
& 419.3 \\
BG
& gNFW
& $9.10^{+0.67}_{-0.49}$
& 16.4
& 59.7
& 76.1 \\
\hline\hline
\end{tabular}
\end{table*}

\clearpage
\section*{Methods}

\noindent\textbf{Stellar samples and selection}
Our primary sample comprises LRGB stars from the APOGEE--Gaia spectrophotometric-distance catalogue used to measure the Galactic rotation curve \citep{Ou2024}. The parent catalogue contains 120,309 stars, combining APOGEE DR17 spectroscopy, Gaia DR3 astrometry and photometry, and 2MASS and WISE photometry. Spectrophotometric parallaxes are inferred from stellar spectra and broad-band photometry using a data-driven model trained on Gaia astrometric parallaxes, with a reported median relative uncertainty of approximately 8\%. We complement this sample with M giants from the LAMOST DR9 catalogue \citep{LiMgiant2023}, adopting the spectrophotometric distances estimated by Qiu et al.\citep{Qiu2023}, with typical relative uncertainties of approximately 25\%.

Both samples adopt the same Galactocentric reference frame as Ou et al.\citep{Ou2024}, with the solar position $(X_\odot,Y_\odot,Z_\odot)=(-8.178,0,0.0208)\,{\rm kpc}$ \citep{GravityCollaboration2019,BennettBovy2019} and velocity $(V_{R,\odot},V_{\phi,\odot},V_{Z,\odot})=(-5.1,247.3,7.8)\,{\rm km\,s^{-1}}$ \citep{ReidBrunthaler2004,Schoenrich2010,GravityCollaboration2019}. Positive $V_R$ denotes outward motion and positive $V_\phi$ follows Galactic rotation. Individual stellar velocity uncertainties, including their covariances where available, are accounted for in the subsequent kinematic analysis.

For both samples, we require a Galactocentric cylindrical radius $R_{\rm GC}\geq6\,{\rm kpc}$ and uncertainties below $20\,{\rm km\,s^{-1}}$ in each velocity component. For LRGB stars, we additionally require $\sigma_{R_{\rm GC}}/R_{\rm GC}<0.1$. These quality-selected samples retain their full spatial coverage and are used to trace the large-scale kinematic structure of the outer disc.

We further construct a thin-disc sample from the LRGB stars towards the Galactic anticentre, requiring $|\phi_{\rm GC}-180^\circ|\leq30^\circ$ and either $|Z_{\rm GC}|<1\,{\rm kpc}$ or $|Z_{\rm GC}|/\RGC<\tan6^\circ$. To reduce contamination from the thick disc, we adopt the chemical selection of Wang et al.\citep{Wang2026}, retaining low-$\alpha$ stars below the lower boundary of the buffer zone,
\begin{equation}
{\rm [Mg/Fe]}<
\begin{cases}
0.19, & {\rm [Fe/H]}<-0.5,\\
-0.16\,{\rm [Fe/H]}+0.11, & -0.5\leq{\rm [Fe/H]}<0,\\
0.11, & {\rm [Fe/H]}\geq0.
\end{cases}
\end{equation}
The spatial and chemical selection criteria are illustrated in Extended Data Fig.~\ref{fig:ed4}a--c. This LRGB thin-disc sample is used to characterise the near-plane kinematic structure and derive the Galactic rotation curves.

\noindent\textbf{Velocity-space decomposition and model comparison.}
We characterize the stellar velocity distribution in radial bins using a three-dimensional Gaussian-mixture model (GMM) that accounts for individual measurement uncertainties \citep{Bovy2011}. We adopt radial bins of width $0.5\,\kpc$ in the inner disc, increasing to $1$ and $2\,\kpc$ at larger radii to retain sufficient stars. For the mixture fits, we retain stars with $120\leq V_\phi<320\,\kms$ and $-140\leq V_R,V_Z<140\,\kms$.

At $R_{\rm GC}<14.5\,\kpc$, the stellar velocity distribution is predominantly single-peaked. Beyond this radius, a distinct concentration of inward-moving stars emerges against the broader velocity distribution. This feature is readily visible at negative $V_R$ in the observed $V_\phi$--$V_R$ distributions of both the LRGB sample (Fig.~1a--c and Extended Data Fig.~\ref{fig:ed1}) and the M-giant sample (Extended Data Fig.~\ref{fig:ed2}), independently of any mixture decomposition. Motivated by this observed change in the velocity distribution, we adopt a single Gaussian component at $R_{\rm GC}<14.5\,\kpc$ and a two-component mixture at larger radii to quantify the ridge and the surrounding background.

To initialize the ridge component, we identify the dominant peak in the smoothed $V_\phi$ distribution of stars with $-40\leq V_R<-10\,\kms$ in each radial bin. We then fit the full three-dimensional velocity distribution, $\mathbf{v}=(V_\phi,V_R,V_Z)$, without imposing the initial peak location or inward-velocity selection as fitting constraints.

For star $i$, the two-component mixture probability density is
\begin{equation}
p(\mathbf{v}_i|\Theta)
=
\sum_{k\in\{\rm bg,ridge\}}
w_k\,
\mathcal{N}
\left(
\mathbf{v}_i
\middle|
\boldsymbol{\mu}_k,
\mathbf{C}_{i,k}
\right),
\label{eq:mix}
\end{equation}
where $w_k$ and $\boldsymbol{\mu}_k$ are the mixture weight and mean velocity of component $k$, respectively, with $w_{\rm bg}+w_{\rm ridge}=1$. The covariance matrix is $\mathbf{C}_{i,k}=\mathbf{C}_{{\rm int},k}+\mathbf{C}_{{\rm obs},i}$, where $\mathbf{C}_{{\rm obs},i}$ is the individual stellar measurement covariance matrix and $\mathbf{C}_{{\rm int},k}={\rm diag}(\sigma_{\phi,k}^2,\sigma_{R,k}^2,\sigma_{Z,k}^2)$ is the intrinsic velocity covariance of component $k$. We therefore assume diagonal intrinsic covariances while retaining off-diagonal measurement covariances in the likelihood.

We maximize the heteroscedastic log-likelihood, $\ln\mathcal{L}=\sum_i\ln p(\mathbf{v}_i|\Theta)$, using an expectation--maximisation algorithm. After fitting, the ridge component is identified based on its proximity to the initial velocity peak, inward radial motion and relatively small azimuthal velocity dispersion. Neither a negative mean radial velocity nor an upper limit on the ridge velocity dispersion is imposed during the fit. The ridge membership probability of star $i$ is
\begin{equation}
P_{{\rm ridge},i}
=
\frac{
w_{\rm ridge}
\mathcal{N}
\left(
\mathbf{v}_i
\middle|
\boldsymbol{\mu}_{\rm ridge},
\mathbf{C}_{i,\rm ridge}
\right)
}{
p(\mathbf{v}_i|\Theta)
}.
\label{eq:membership}
\end{equation}
For analyses requiring individual stellar membership, we select high-probability ridge and background members with $P_{\rm ridge}>0.6$ and $P_{\rm ridge}<0.4$, respectively.

We estimate parameter uncertainties from 1,000 bootstrap realisations in each radial bin, resampling stars with replacement while preserving their associated measurement covariance matrices. We report the medians and 16th--84th percentile intervals of the bootstrap distributions. At $R_{\rm GC}\geq14.5\,\kpc$, we also fit a single Gaussian to the same stars in each bootstrap realisation, providing a matched estimate of the all-star velocity moments for the subsequent Jeans analysis.

We assess the relative support for the one- and two-component models using the Akaike and Bayesian information criteria \citep{Akaike1974,Schwarz1978}, ${\rm AIC}=2d-2\ln\mathcal{L}_{\max}$ and ${\rm BIC}=d\ln N-2\ln\mathcal{L}_{\max}$, where $N$ is the number of stars and $d$ is the number of free parameters (6 and 13 for the one- and two-component models, respectively). We define $\Delta{\rm AIC}={\rm AIC}_{2G}-{\rm AIC}_{1G}$ and analogously for BIC, such that negative values favour the two-component model. These criteria provide complementary measures of model preference rather than formal detection significances.

\noindent\textbf{Anticentre comparison samples.}
To investigate the connection between the ridge and known Galactic anticentre overdensities, we compare our wider-footprint LRGB and M-giant samples with stellar populations from the literature. For spatial and chemical comparisons, we select ridge members with $P_{\rm ridge}>0.6$, whereas the kinematic profiles of the ridge and background are obtained directly from the mixture fits. All comparison samples are placed in the same Galactocentric reference frame, using Gaia DR3 astrometry where available. We also include the published AC2 kinematic track from Bernet et al.\citep{Bernet2024}.

\textit{Northern Monoceros (R2021).}
We adopt the northern Monoceros membership catalogue identified in Gaia DR2 proper-motion space by Ramos et al.\citep{Ramos2021} and cross-match it with Gaia DR3. We preferentially use StarHorse photo-astrometric distances with quality flag \texttt{0000}, supplemented by Bailer-Jones photogeometric or geometric distances where necessary \citep{Anders2022,BailerJones2021}. Spectroscopic line-of-sight velocities are obtained from Gaia DR3, LAMOST DR12, APOGEE DR17 and DESI DR1 \citep{GaiaDR3,Katz2023,LAMOSTDR12,Abdurrouf2022,DESIDR1}, retaining their original survey velocity scales. This yields 3,307 stars with the phase-space information required for the kinematic analysis. For the chemical comparison, we use APOGEE DR17 iron and magnesium abundances with zero ASPCAP and individual abundance quality flags, yielding 211 stars.

\textit{Triangulum--Andromeda (A2023, B2018 and S2014).}
For the sample of Abuchaim et al.\citep{Abuchaim2023}, we combine the published spectroscopic velocities and LTE abundances with Gaia DR3 astrometry and StarHorse distances \citep{Anders2022}, retaining 22 stars with orbital eccentricities $e\leq0.4$, heliocentric distances of 10--25 kpc and relative distance uncertainties below 30\%. For the sample of Bergemann et al.\citep{Bergemann2018}, we supplement the published distances, velocities and abundances with Gaia DR3 astrometry, retaining six TriAnd stars with $e\leq0.4$. We also include the published stellar positions of TriAnd 1 and 2 from Sheffield et al.\citep{Sheffield2014} in the spatial comparison.

\textit{Galactic Anticentre Substructure (D2025).}
We adopt the 594 GASS members identified by Ding et al.\citep{Ding2025}, using their Gaia DR3 astrometry, spectroscopic line-of-sight velocities and spectrophotometric distances from Qiu et al.\citep{Qiu2023}. For the chemical comparison, we use APOGEE DR17 abundances with the same quality criteria as for the Monoceros sample. We divide the GASS sample into northern and southern populations according to Galactic latitude to examine their kinematic differences.

The radial and azimuthal velocity profiles of Monoceros and GASS are represented by medians in Galactocentric radial bins, whereas the more sparsely sampled TriAnd populations are represented by their respective sample medians. For Extended Data Fig.~\ref{fig:ed3}d, we estimate the intrinsic azimuthal velocity dispersions of the literature samples using Gaussian likelihoods that account for individual stellar velocity uncertainties, with uncertainty intervals obtained from the profile likelihood.

\noindent\textbf{Axisymmetric Jeans analysis.}
We derive the all-star and background (BG) rotation curves from the same LRGB thin-disc sample using the axisymmetric Jeans framework adopted by Ou et al.\citep{Ou2024}. Assuming dynamical equilibrium and neglecting the velocity-ellipsoid tilt term, the circular speed is given by \citep{BinneyTremaine2008}
\begin{equation}
V_c^2(R)
=
\overline{V_\phi^2}
-
\overline{V_R^2}
\left[
1
+
\frac{\partial\ln n_\star}{\partial\ln R}
+
\frac{\partial\ln\overline{V_R^2}}{\partial\ln R}
\right],
\label{eq:jeans}
\end{equation}
where $n_\star$ is the stellar tracer density and $\overline{V_j^2}=\mu_j^2+\sigma_j^2$ \citep{Eilers2019,Wang2023,Jiao2023,Ou2024}. The kinematic quantities are obtained from the single-component fits for the all-star population and from the broad component of the two-component mixture fits for the BG population. At $R_{\rm GC}<14.5\,\kpc$, the two calculations use identical binned kinematics.

For the all-star population, we adopt an exponential tracer-density profile, $n_{\star,\rm all}(R)\propto\exp(-R/h_{n_\star})$, with $h_{n_\star}=3\pm0.5\,\kpc$. For the BG population, we account for its changing mixture fraction with radius by adopting $n_{\star,\rm BG}(R)\propto w_{\rm BG}(R)\exp(-R/h_{n_\star})$, where $w_{\rm BG}=1-w_{\rm ridge}$. We model the radial ridge-fraction profile using a Gaussian process with a Mat\'ern-$3/2$ kernel in logit space \citep{RasmussenWilliams2006} (Extended Data Fig.~\ref{fig:ed4}d). The corresponding logarithmic density gradients are $-R/h_{n_\star}$ for the all-star population and $-R/h_{n_\star}+\partial\ln w_{\rm BG}/\partial\ln R$ for the BG population.

Following Ou et al.\citep{Ou2024}, we model the radial root-mean-square (RMS) velocity profile as $\sqrt{\overline{V_R^2}}=A\exp(-R/h_{R,\rm rms})$, fitting the all-star and BG populations separately across all available radial bins. The fitted profiles are used in Eq.~(\ref{eq:jeans}), with $\partial\ln\overline{V_R^2}/\partial\ln R=-2R/h_{R,\rm rms}$. We repeat the profile fitting for each bootstrap realisation to account for its uncertainty.

We propagate uncertainties in the stellar kinematics, tracer-density scale length and BG fraction through Monte Carlo realisations of Eq.~(\ref{eq:jeans}), reporting the median and 16th--84th percentile interval of the inferred circular speeds. Both rotation curves are derived within the same dynamical framework, with differences arising from the separation of the ridge and the corresponding adjustment to the tracer-density profile.

To identify the origin of the difference between the two rotation curves, we evaluate the contribution of each term in Eq.~(\ref{eq:jeans}) to $\Delta V_c^2=V_{c,\rm BG}^2-V_{c,\rm all}^2$. The resulting rotation curves and their term-by-term differences are presented in Extended Data Fig.~\ref{fig:ed4}e,f. The difference in the outer disc is driven primarily by the slower rotation of the ridge relative to the background, with the remaining Jeans terms making substantially smaller contributions.

\noindent\textbf{Galactic mass modelling and halo fits.}
We adopt the six-component axisymmetric baryonic mass model of Ou et al.\citep{Ou2024}, comprising a stellar disc, a stellar bulge, warm and cold dust, and atomic and molecular gas. All baryonic masses and radial scale lengths are fixed to the values listed in Table~2 of Ou et al.\citep{Ou2024}. For the disc, dust and gas components, we adopt the razor-thin exponential-disc approximation \citep{Freeman1970}, with surface densities $\Sigma_i(R)=M_{0,i}\exp(-R/R_{d,i})/(2\pi R_{d,i}^2)$, where $M_{0,i}$ and $R_{d,i}$ are the total mass and radial scale length of component $i$, respectively. Their contributions to the circular speed are
\begin{equation}
V_i^2(R)=
\frac{2GM_{0,i}}{R_{d,i}}y_i^2
\left[I_0(y_i)K_0(y_i)-I_1(y_i)K_1(y_i)\right],
\label{eq:baryon_disk}
\end{equation}
where $y_i=R/(2R_{d,i})$, and $I_n$ and $K_n$ are modified Bessel functions. The stellar bulge follows the Hernquist model \citep{Hernquist1990} adopted by de Salas et al.\citep{deSalas2019}, with $V_{\rm bulge}^2(R)=GM_{\rm bulge}R/(R+r_b)^2$. The total baryonic contribution is $V_{\rm bar}^2(R)=\sum_i V_i^2(R)+V_{\rm bulge}^2(R)$.

We fit the all-star and BG rotation curves independently using the same fixed baryonic model and two spherical dark matter halo profiles. The total model circular speed is $V_{\rm model}^2(R)=V_{\rm bar}^2(R)+GM_{\rm DM}(<R)/R$. We consider the generalised Navarro--Frenk--White (gNFW) \citep{Navarro1997,Zhao1996} and Einasto \citep{Navarro2004} density profiles,
\begin{align}
\rho_{\rm gNFW}(r)
&=\rho_s
\left(\frac{r}{r_s}\right)^{-\beta}
\left(1+\frac{r}{r_s}\right)^{\beta-3},
\label{eq:gnfw}\\
\rho_{\rm Ein}(r)
&=\rho_{-2}
\exp\left[-\frac{2}{\alpha}
\left\{\left(\frac{r}{r_{-2}}\right)^\alpha-1\right\}\right],
\label{eq:einasto}
\end{align}
where $\beta$ controls the inner logarithmic density slope of the gNFW profile and $\alpha$ controls the shape of the Einasto profile. For the posterior sampling, both profiles are parameterised by the halo-only mass $M_{200}^{\rm DM}$, concentration $c_{200}^{\rm DM}$ and the corresponding shape parameter. We define $M_{200}^{\rm DM}=M_{\rm DM}(<R_{200}^{\rm DM})=(4\pi/3)(200\rho_{\rm crit})(R_{200}^{\rm DM})^3$ and $c_{200}^{\rm DM}=R_{200}^{\rm DM}/r_{-2}$, where $r_{-2}$ is the radius at which the logarithmic dark matter density slope equals $-2$. For the gNFW profile, $r_{-2}=(2-\beta)r_s$. The critical density is evaluated at $H_0=67.4\,\mathrm{km\,s^{-1}\,Mpc^{-1}}$ \citep{Planck2020}.

We sample the posterior distributions using \texttt{emcee}\citep{ForemanMackey2013}, adopting uniform priors over $10.5\leq\log_{10}(M_{200}^{\rm DM}/\Msun)\leq13.5$, $0\leq\log_{10}c_{200}^{\rm DM}\leq\log_{10}50$, and either $0\leq\beta\leq1.99$ for gNFW or $0.001\leq\alpha\leq2$ for Einasto. The likelihood is based solely on the inferred disc circular speeds, with $\ln\mathcal{L}=-\chi^2_{\rm RC}/2$ and $\chi^2_{\rm RC}=\sum_i[V_{\rm model}(R_i)-V_{{\rm c},i}]^2/s_i^2$, where $s_i$ is the upper or lower uncertainty according to whether the model prediction lies above or below the measured circular speed. Covariances between radial bins are neglected. We use the minimum sampled chi-square, $\chi^2_{\rm RC,min}$, to compare the rotation-curve fits.

For each halo model, we derive the total enclosed mass from the posterior samples, $M_{\rm tot}(<r)=M_{\rm DM}(<r)+M_{\rm bar}(<r)$. Consistent with the adopted baryonic model, the enclosed baryonic mass is
\begin{equation}
M_{\rm bar}(<r)=
\sum_i M_{0,i}
\left[
1-\left(1+\frac{r}{R_{d,i}}\right)
\exp\left(-\frac{r}{R_{d,i}}\right)
\right]
+
M_{\rm bulge}\frac{r^2}{(r+r_b)^2}.
\label{eq:baryon_mass}
\end{equation}
Throughout this work, the reported Galactic mass $M_{200}$ includes both dark matter and baryons within the radius $R_{200}$, defined by
\begin{equation}
M_{200}
=
M_{\rm DM}(<R_{200})+M_{\rm bar}(<R_{200})
=
\frac{4\pi}{3}(200\rho_{\rm crit})R_{200}^3.
\label{eq:m200}
\end{equation}
We determine $R_{200}$ numerically from the posterior samples and define the corresponding concentration as $c_{200}=R_{200}/r_{-2}$. We report the medians and 16th--84th percentile intervals of the resulting posterior distributions. Extended Data Fig.~\ref{fig:ed5} shows the joint posterior distributions after this transformation.

We assess the external consistency of the inferred mass models using enclosed-mass measurements compiled by Hunt and Vasiliev.\citep{HuntVasiliev2025} These measurements are not included in the halo likelihood. For visual comparison in Fig.~\ref{fig:mass}, we express them as spherical-equivalent speeds, $V_{\rm eq}(r)=\sqrt{GM(<r)/r}$, transforming their uncertainty intervals accordingly.

We quantify the agreement with the 30 literature mass measurements beyond the outermost rotation-curve measurement at $24\,\kpc$ using a descriptive discrepancy statistic in logarithmic mass space,
\begin{equation}
\chi^2_{\rm outer}
=
\sum_{r_i>24\,\kpc}
\frac{(\widetilde{m}_i-m_{{\rm obs},i})^2}
{s_{{\rm model},i}^2+s_{{\rm obs},i}^2},
\label{eq:chi2_outer}
\end{equation}
where $m=\log_{10}[M_{\rm tot}(<r)/\Msun]$, $\widetilde{m}_i$ and $s_{{\rm model},i}$ are the median and sample standard deviation of the posterior predictions in logarithmic mass, and $s_{{\rm obs},i}$ is the upper or lower published uncertainty according to the sign of $\widetilde{m}_i-m_{{\rm obs},i}$. We report $\chi^2_{\rm outer}$ and $\chi^2_{\rm RC+outer}=\chi^2_{\rm RC,min}+\chi^2_{\rm outer}$ in Table~\ref{tab:halo_fits} as descriptive measures of consistency across disc and halo scales rather than formal joint-fit statistics, given the possible correlations and shared systematic uncertainties among the literature measurements.

\noindent\textbf{Data availability.}
The APOGEE--Gaia spectrophotometric catalogue is available with Ou et al.\citep{Ou2024} The LAMOST M-giant catalogue and adopted distances are available from Li et al.\citep{LiMgiant2023} and Qiu et al.,\citep{Qiu2023} respectively. Gaia DR3 astrometry is available through the ESA Gaia Archive (\url{https://gea.esac.esa.int/archive/}). The published comparison samples and distance catalogues are cited in Methods. The derived comparison tables, figure source data and rotation curves are available from the corresponding authors upon reasonable request.

\noindent\textbf{Code availability.}
The analysis uses the publicly available Python packages NumPy \citep{Harris2020}, SciPy \citep{Virtanen2020}, Astropy \citep{AstropyCollaboration2022}, pandas \citep{McKinney2010}, scikit-learn \citep{Pedregosa2011}, Matplotlib \citep{Hunter2007} and \texttt{emcee} \citep{ForemanMackey2013}. The primary custom codes developed for sample selection, peak finding, three-dimensional error-aware Gaussian-mixture decomposition, Jeans rotation-curve calculation and dark-matter halo fitting will be made publicly available in a public repository upon publication (and are available from the corresponding authors upon request during peer review).

\vspace{0.5em}
\noindent\textbf{Acknowledgements.}
We thank Jing Li, Xiaowei Ou, Shun-Fan Wang, Lais Borbolato Soares and Marcel Bernet for helpful discussions.
This work is supported in part by NSFC under grant of No.~12588101. Y.H. acknowledges the support from the National Science Foundation of China (NSFC grant No. 12422303), the National Key R\&D Programme of China (grant No. 2025YFF0510603), and the Fundamental Research Funds for the Central Universities (grant Nos. 118900M122, E5EQ3301X2, and E4EQ3301X2).
This work has made use of data from the European Space Agency (ESA) mission Gaia (\url{https://www.cosmos.esa.int/gaia}), processed by the Gaia Data Processing and Analysis Consortium (DPAC). Guoshoujing Telescope (the Large Sky Area Multi-Object Fibre Spectroscopic Telescope, LAMOST) is a National Major Scientific Project built by the Chinese Academy of Sciences. Funding for the Sloan Digital Sky Survey IV has been provided by the Alfred P. Sloan Foundation, the U.S. Department of Energy Office of Science, and the Participating Institutions.


\vspace{0.5em}
\noindent\textbf{Competing interests.}
The authors declare no competing interests.

\clearpage
\begingroup\setstretch{1.14}\setlength{\bibsep}{0.52em}
\bibliographystyle{naturemagdoi}
\bibliography{references}
\endgroup

\clearpage
\setcounter{figure}{0}
\renewcommand{\theHfigure}{ED.\arabic{figure}}

\begin{figure}[p]
\centering
\includegraphics[width=\textwidth,height=0.70\textheight,keepaspectratio]{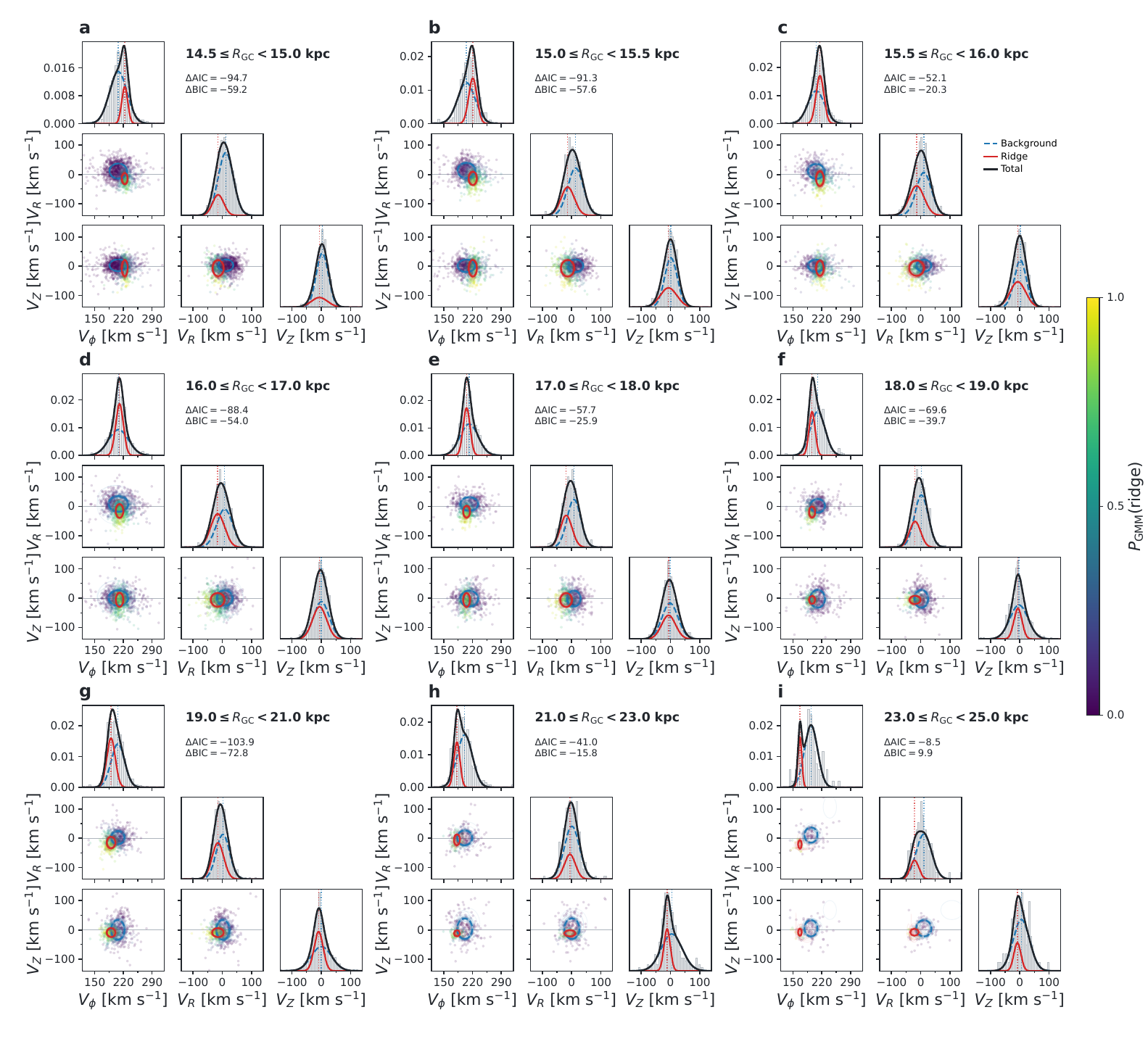}
\captionsetup{labelformat=empty}
\caption{\textbf{Extended Data Fig. 1. Three-dimensional velocity decomposition of APOGEE--Gaia giants.}
\textbf{a--i,} One-dimensional marginals and two-dimensional projections of $(V_\phi,V_R,V_Z)$ for the wider-footprint LRGB sample in nine radial bins from 14.5 to 25 kpc. Individual stars are coloured by their ridge membership probability $P_{\rm ridge}$. Red solid and blue dashed curves and intrinsic $1\sigma$ velocity ellipses represent the ridge and background components, respectively, using the median bootstrap parameters. Faint ellipses show individual bootstrap realisations, and black curves show the total mixture model. Annotations give the two-component minus one-component AIC and BIC; negative values favour the two-component model.}
\label{fig:ed1}
\end{figure}

\begin{figure}[p]
\centering
\includegraphics[width=\textwidth,height=0.70\textheight,keepaspectratio]{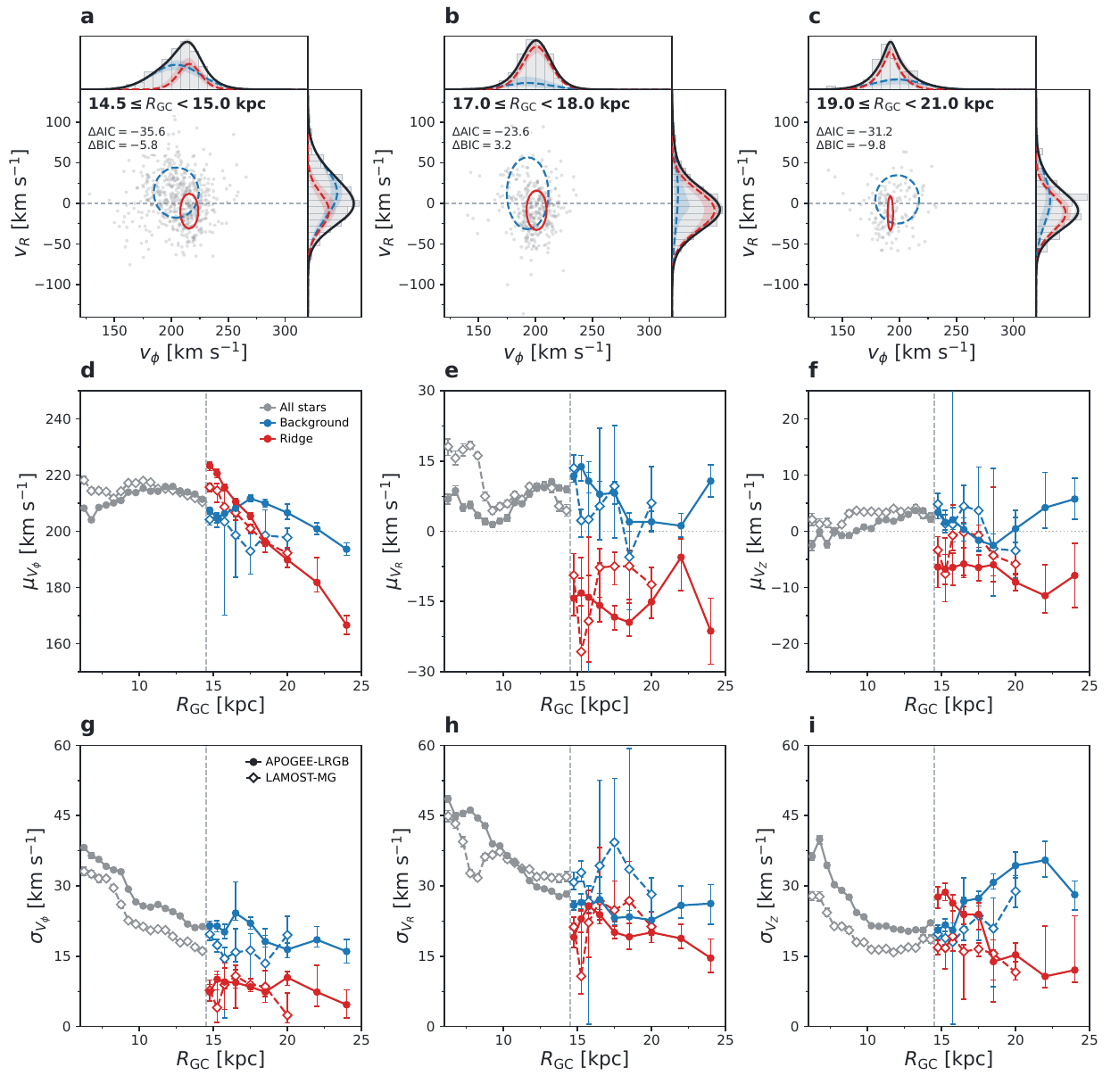}
\captionsetup{labelformat=empty}
\caption{\textbf{Extended Data Fig. 2. The ridge in LAMOST M giants and radial kinematic trends.}
\textbf{a--c,} $V_\phi$--$V_R$ distributions of LAMOST M giants in three representative radial bins, with intrinsic $1\sigma$ velocity ellipses and measurement-error-convolved marginal distributions as in Fig.~1. Annotations give $\Delta$AIC and $\Delta$BIC relative to the matched single-component fit.
\textbf{d--f,} Mean azimuthal, radial and vertical velocities.
\textbf{g--i,} Corresponding intrinsic velocity dispersions. Filled circles and open diamonds denote the wider-footprint APOGEE--Gaia LRGB and LAMOST M-giant samples, respectively. Grey, red and blue denote all stars, the ridge and the background, respectively. The vertical dashed line marks the onset of the two-component decomposition at $R_{\rm GC}=14.5$\,kpc. Error bars and shaded bands indicate the 16th--84th percentiles of the bootstrap distributions.}
\label{fig:ed2}
\end{figure}

\begin{figure}[p]
\centering
\includegraphics[width=\textwidth,height=0.70\textheight,keepaspectratio]{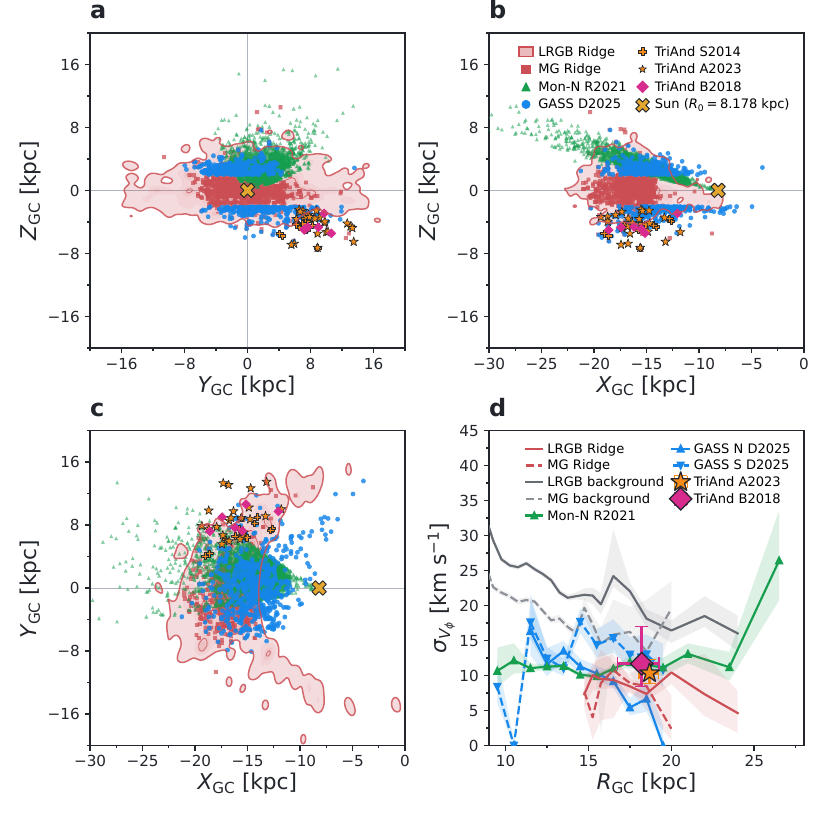}
\captionsetup{labelformat=empty}
\caption{\textbf{Extended Data Fig. 3. Three-dimensional extent and azimuthal dispersion of the anticentre structures.}
\textbf{a--c,} $Y_{\rm GC}$--$Z_{\rm GC}$, $X_{\rm GC}$--$Z_{\rm GC}$ and $X_{\rm GC}$--$Y_{\rm GC}$ projections of ridge members ($P_{\rm ridge}>0.6$) and literature samples, with labels as in Fig.~2. Red contours and shading show the smoothed spatial density of LRGB ridge members. Yellow crosses mark the position of the Sun.
\textbf{d,} Intrinsic azimuthal velocity dispersions of the ridge (red) and background (grey) for the LRGB (solid) and MG (dashed) samples, with the background profiles joined to the single-component results at $R_{\rm GC}<14.5$\,kpc. Monoceros and GASS are shown in radial bins, and each spectroscopic TriAnd sample is represented by a single dispersion estimate at its median radius. Uncertainty bands indicate the 16th--84th bootstrap percentiles for the fitted components and 68\% profile-likelihood intervals for the literature samples. TriAnd vertical error bars show the same profile-likelihood intervals, whereas horizontal error bars indicate bootstrap uncertainties in the median radii, incorporating individual radius uncertainties where available.}
\label{fig:ed3}
\end{figure}

\begin{figure}[p]
\centering
\includegraphics[width=\textwidth,height=0.70\textheight,keepaspectratio]{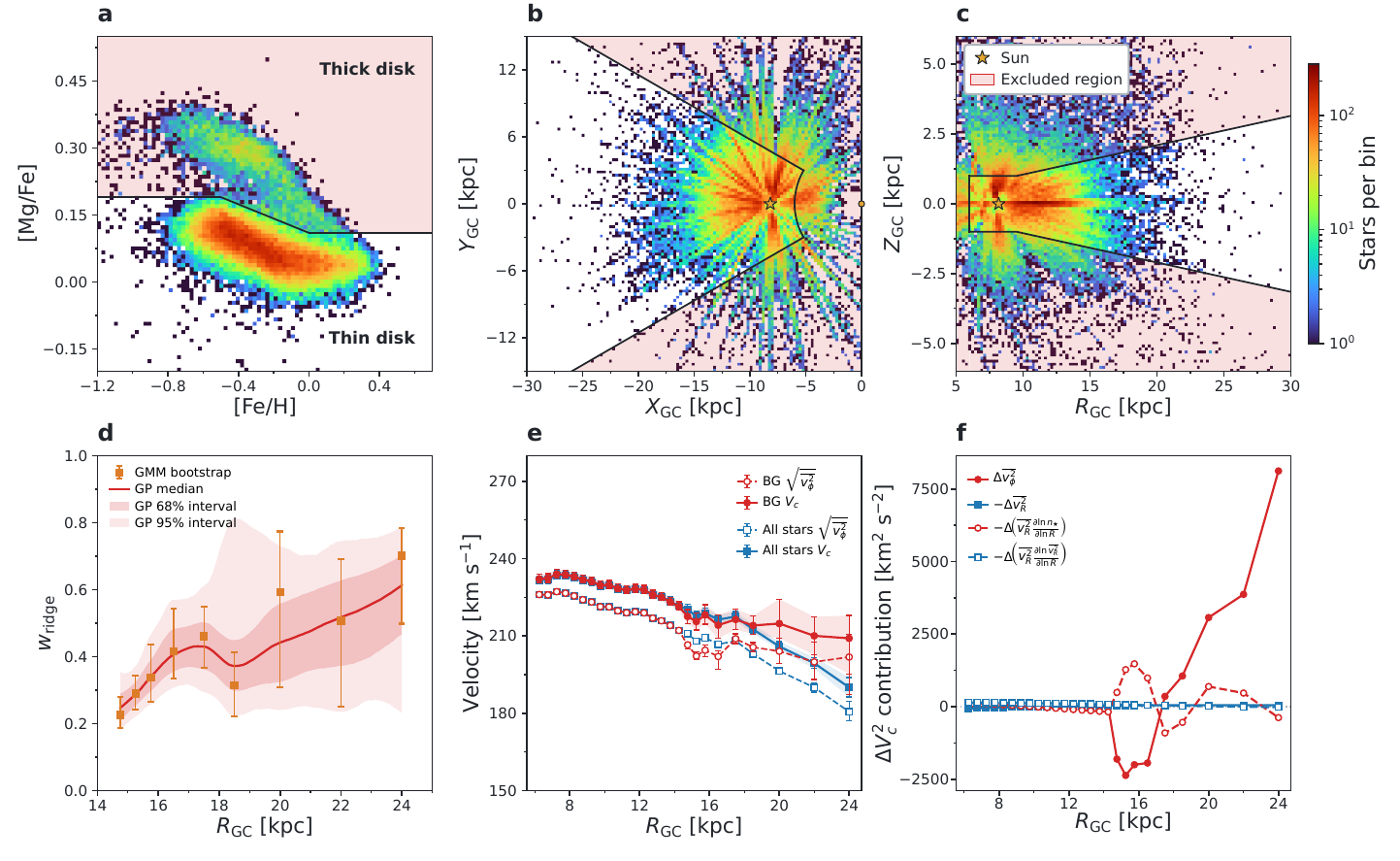}
\captionsetup{labelformat=empty}
\caption{\textbf{Extended Data Fig. 4. Tracer selection and Jeans rotation-curve workflow.}
\textbf{a--c,} Chemical, azimuthal and vertical selection criteria for the near-plane LRGB sample. Pink shading indicates excluded regions, colour gives stellar counts per bin on a logarithmic scale, and yellow stars mark the position of the Sun.
\textbf{d,} Fitted ridge mixture weights (orange) with bootstrap uncertainties and the logit-space Gaussian-process reconstruction, showing the median (red) and central 68\% and 95\% intervals.
\textbf{e,} Jeans-inferred circular speeds (filled markers) and azimuthal root-mean-square speeds (open markers) for the all-star (blue) and BG (red) populations. Error bars and shaded bands in \textbf{d,e}, other than the GP intervals, indicate the 16th--84th percentile intervals of the corresponding distributions.
\textbf{f,} BG-minus-all-star differences in the four terms of the radial Jeans equation, which sum to $\Delta V_c^2=V_{c,\rm BG}^2-V_{c,\rm all}^2$.}
\label{fig:ed4}
\end{figure}

\begin{figure}[p]
\centering
\includegraphics[width=\textwidth,height=0.70\textheight,keepaspectratio]{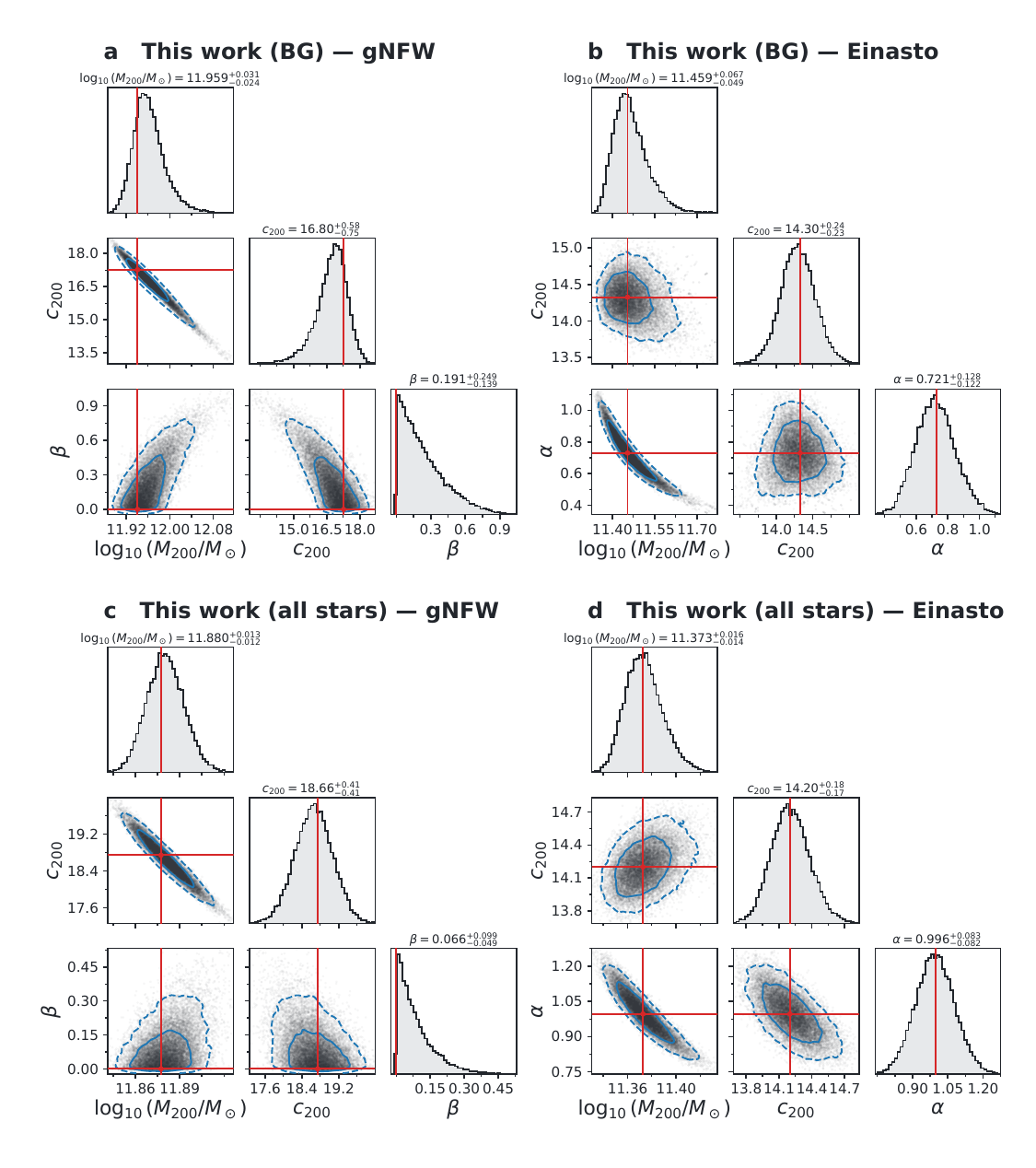}
\captionsetup{labelformat=empty}
\caption{\textbf{Extended Data Fig. 5. Posterior distributions of the halo fits.}
\textbf{a,b,} BG rotation-curve fits with gNFW and Einasto haloes, respectively.
\textbf{c,d,} Corresponding all-star fits. Diagonal and off-diagonal panels show marginal and joint posterior distributions, respectively, of the Galactic mass $M_{200}$, concentration $c_{200}$ and halo shape parameter ($\beta$ for gNFW and $\alpha$ for Einasto). The mass includes both dark matter and baryons within $R_{200}$, with $c_{200}=R_{200}/r_{-2}$. Solid and dashed blue contours enclose 68\% and 95\% of the posterior probability, respectively. Red lines and points mark the highest-posterior-probability sample. Annotations give posterior medians and 16th--84th percentile intervals.}
\label{fig:ed5}
\end{figure}

\end{document}